# $\beta$-$Ga_2O_3$ Electronics for Radiation-Exposed Satellites

Imteaz Rahaman[1], Botong Li[1], Sherry J. Yennello[2], Michael A. Scarpulla[1,3], Kai Fu[1,*]

[1]Department of Electrical and Computer Engineering, University of Utah, UT, USA

[2]Department of Chemistry, Texas A&M University, TX, USA

[3]Department of Materials Science and Engineering, University of Utah, Salt Lake City, UT, USA

*Corresponding author: kai.fu@utah.edu

***Abstract*—$\beta$-$Ga_2O_3$ is attracting interest in spacecraft electronics because its ultrawide bandgap, high projected critical field, melt-grown native substrates, and intrinsic solar-blind response promise compact high-voltage power devices and filter-free ultraviolet detectors. Radiation tolerance, however, is frequently inferred from isolated material or device results. This review connects orbital radiation environments to defect physics, device degradation, and qualification decisions for $\beta$-$Ga_2O_3$ electronics. We identify credible insertion points in satellite power, propulsion, protection, and sensing functions, and compare reported small-spacecraft power-management and electric-propulsion supply requirements with $\beta$-$Ga_2O_3$ blocking-voltage records; kilovolt capability is relevant chiefly to propulsion output stages. A curated corpus of 45 papers and 49 radiation exposure records is analyzed by radiation source, test article, test realism, and hardware maturity. Most studies used unbiased irradiation at a single temperature and were rarely replicated. Reported carrier-removal rates span more than two orders of magnitude; in the one study that attempted a full defect balance, detected deep levels accounted for only about 40–45% of the carrier loss; and recovery depends on electric field and annealing temperature. In the MOSFETs tested, the gate stack, rather than the bulk channel, limits the ionizing-dose response, and single-event burnout has been observed at about 36–48% of the measured breakdown voltage in the diodes for which it was reported. No package-, subsystem-, or flight-level evidence was located. We conclude that readiness is application-specific and propose an evidence-gated pathway from mission definition to flight demonstration.**

***Index Terms—*** *$\beta$-$Ga_2O_3$, displacement damage, power electronics, radiation effects, single-event burnout (SEB), space qualification, total ionizing dose (TID).*

## I. Introduction

Spacecraft are being asked to process more data, operate at higher power, and remain functional for longer missions in more demanding orbits. Payloads such as synthetic aperture radar, optical crosslinks, and on-board processing are increasing the power that small-spacecraft power management and distribution (PMAD) units must handle [1], and electric propulsion is moving from large geostationary platforms to small satellites, where power-processing units (PPUs) must generate kilovolt outputs from low-voltage buses [2], [3]. Both trends favor semiconductors that block high voltage in thin, low-loss drift layers. The space experience with SiC carries a warning for any such technology. Heavy ions and high-energy protons can trigger destructive single-event burnout (SEB) in SiC power devices at reverse biases well below the rated breakdown voltage [4], so the usable voltage of a power device in orbit is set by its radiation response rather than by its datasheet rating. An emerging power semiconductor proposed for spaceflight must be judged by the same standard.

$\beta$-$Ga_2O_3$ is the most prominent such candidate. Its bandgap of about 4.8 eV, projected critical field of about 8 MV/cm, melt-grown substrates, and absorption edge near 255 nm have produced laboratory blocking voltages above 10 kV and an active solar-blind photodetector literature [5]. Its strong ionic bonding and high displacement energies are frequently cited as evidence of intrinsic radiation hardness. Yet the radiation literature is fragmented across particle species, energies, fluence and dose conventions, irradiation biases, device architectures, and material survival, which is often reported but does not establish device readiness.

This review addresses that gap from a device and qualification perspective. Section II maps orbital radiation populations onto satellite functions and identifies credible $\beta$-$Ga_2O_3$ insertion points. Section III describes the three radiation failure pathways. Section IV compares reported spacecraft power-supply requirements with $\beta$-$Ga_2O_3$ voltage capability. Section V audits the experimental evidence base. Sections VI and VII synthesize defect-level and device-level responses. Section VIII proposes an evidence-gated qualification pathway, and Section IX concludes. Throughout, we distinguish measured degradation from inferred mechanism, destructive thresholds from survival limits, and material tolerance from component and system readiness.

## II. Mission Radiation Environments and the $\beta$-$Ga_2O_3$ Opportunity

### *A. Orbital Radiation Populations and Exposed Satellite Functions*

Fig. 1(a) summarizes the radiation populations encountered across orbits and the satellite subsystems they reach. Three populations dominate: trapped electrons and protons in the Van Allen belts, galactic cosmic rays (GCRs), and solar energetic particles (SEPs) [6], [7]. GCRs consist of protons and fully ionized heavy nuclei with energies up to many GeV per nucleon. SEPs are sporadic, mostly protons, and most frequent around solar maximum [6], [7]. Spacecraft surfaces and dielectrics also accumulate charge from the surrounding plasma, and penetrating electrons charge internal dielectrics [8]. The mix depends strongly on orbit.

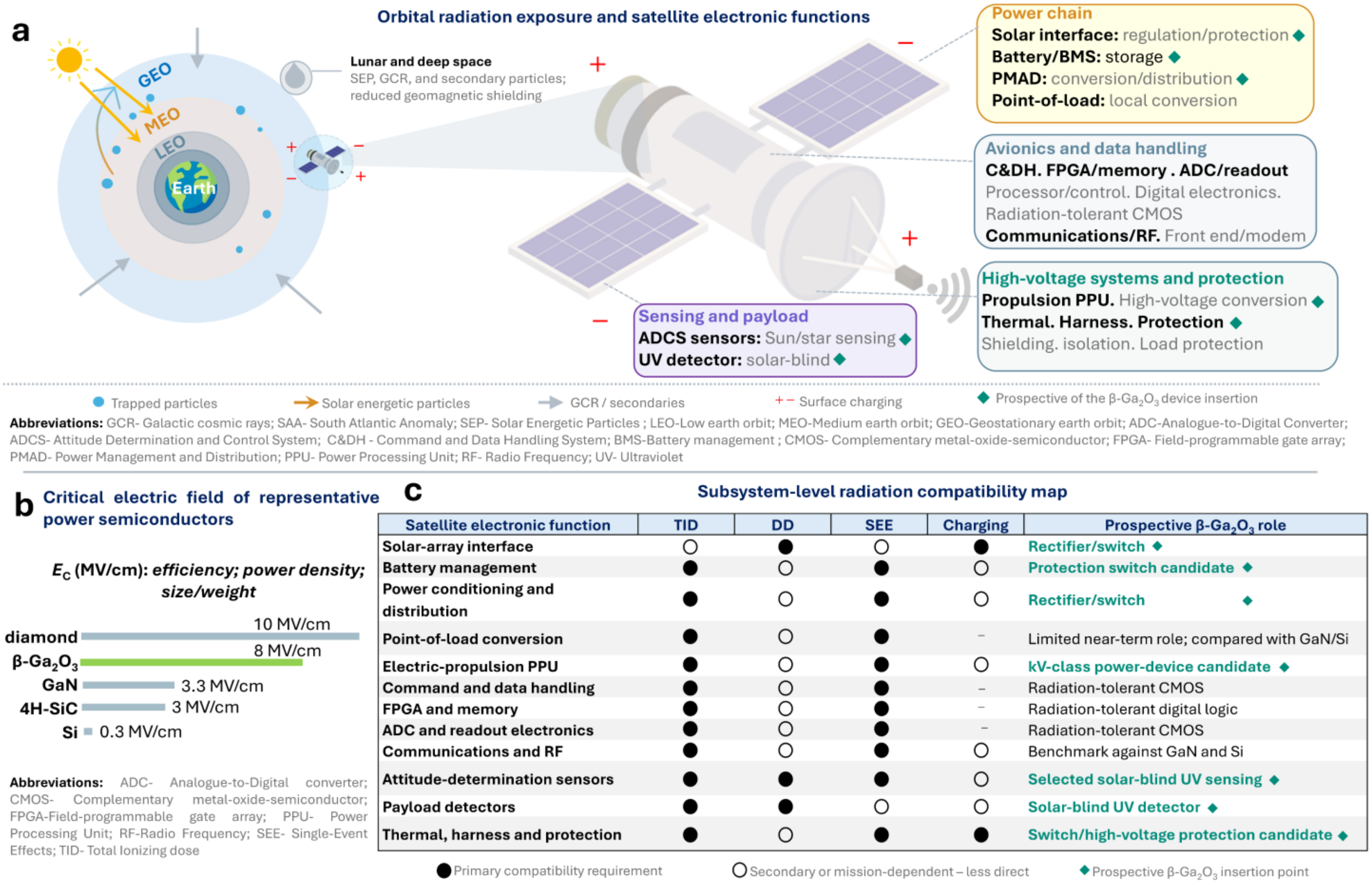

**c** **Subsystem-level radiation compatibility map**

| Satellite electronic function | TID | DD | SEE | Charging | Prospective $\beta$-$Ga_2O_3$ role |
|---|---|---|---|---|---|
| Solar-array interface | ○ | ● | ○ | ● | Rectifier/switch ◆ |
| Battery management | ● | ○ | ● | ○ | Protection switch candidate ◆ |
| Power conditioning and distribution | ● | ○ | ● | ○ | Rectifier/switch ◆ |
| Point-of-load conversion | ● | ○ | ● | – | Limited near-term role; compared with GaN/Si |
| Electric-propulsion PPU | ● | ○ | ● | ○ | kV-class power-device candidate ◆ |
| Command and data handling | ● | ○ | ● | – | Radiation-tolerant CMOS |
| FPGA and memory | ● | ○ | ● | – | Radiation-tolerant digital logic |
| ADC and readout electronics | ● | ○ | ● | – | Radiation-tolerant CMOS |
| Communications and RF | ● | ○ | ● | ○ | Benchmark against GaN and Si |
| Attitude-determination sensors | ● | ● | ● | ○ | Selected solar-blind UV sensing ◆ |
| Payload detectors | ● | ● | ○ | ○ | Solar-blind UV detector ◆ |
| Thermal, harness and protection | ● | ○ | ● | ● | Switch/high-voltage protection candidate ◆ |

● Primary compatibility requirement ○ Secondary or mission-dependent – less direct ◆ Prospective $\beta$-$Ga_2O_3$ insertion point

Fig. 1. Orbital radiation exposure, satellite electronic functions, and prospective $\beta$-$Ga_2O_3$ roles. (a) Dominant radiation populations across LEO, MEO, GEO, and lunar/deep-space environments, with representative radiation-exposed satellite subsystems [6], [7], [8]; green diamonds indicate prospective $\beta$-$Ga_2O_3$ insertion points. (b) Commonly cited critical electric fields of representative power semiconductors [9], [10]. (c) Subsystem-level compatibility map for TID, DD, SEE, and spacecraft charging; filled and open circles denote primary and secondary or mission-dependent requirements, dashes indicate limited direct relevance, and green diamonds denote prospective insertion points.

In low Earth orbit (LEO), the geomagnetic field screens much of the environment, and dose accumulates mainly during passes through the South Atlantic Anomaly [6], [7]. For a representative 500 km, 85° orbit behind 0.20 cm of aluminum, NASA estimates a trapped-particle dose of about 1.4 krad (Si) per year, rising to about 2.1 krad (Si) per year when SEP contributions are included, which is already comparable to the 2–10 krad (Si) tolerance typical of commercial parts [1]. Because the trapped-belt models (AP-8 and AE-8 [11], [12]) are poorly constrained at these low altitudes, such estimates are extrapolated, and a radiation design margin of 2 is recommended [1], [13]. Medium Earth orbits traverse the belts and experience some of the harshest combined total-ionizing-dose (TID) and displacement-damage (DD) environments near Earth [6]. Geostationary orbit is dominated by outer-belt electrons, which drive surface and internal charging and accumulate substantial TID over long missions [6], [8]. Lunar and deep-space missions lie outside the belts. Their background dose rate is lower, although a single large SEP event can dominate the mission dose, and high-linear-energy-transfer (LET) GCR ions cannot be shielded effectively, so single-event effects (SEE) become the governing constraint [6], [7].

Fig. 1(a) groups the exposed electronics into four functional clusters: the power chain (solar-array interface, battery management, PMAD, and point-of-load conversion); avionics and data handling (command and data handling, field-programmable gate arrays and memory, analog-to-digital readout, and communications); high-voltage systems and protection (propulsion PPUs and thermal, harness, and load protection); and sensing and payload (attitude-determination sensors and ultraviolet detectors). The same device can therefore be limited by different mechanisms on different missions—cumulative oxide charging in one orbit [14], carrier removal in another [15], and destructive heavy-ion strikes in cislunar space [16]. Radiation tolerance must therefore be judged against a defined mission rather than stated generically.

### *B. Material Case and System Constraints*

The principal appeal of $\beta$-$Ga_2O_3$ is shown in Fig. 1(b). Its projected critical electric field of about 8 MV/cm exceeds the commonly cited values of about 2.5–3 MV/cm for 4H-SiC and 3.3 MV/cm for GaN. It is more than an order of magnitude above that of Si (about 0.3 MV/cm) and approaches that of diamond (about 10 MV/cm) [9], [10]. Because the unipolar figure of merit scales with the cube of the critical field [17], $\beta$-$Ga_2O_3$ retains a large advantage despite its modest electron mobility (about 300 $cm^2 \cdot V^{-1} \cdot s^{-1}$, compared with about 1000 for 4H-SiC and 1250 for GaN): its Baliga figure of merit is about 3200 times that of Si, compared with about 320 for 4H-SiC and 850 for GaN [10]. In principle, a given blocking voltage can therefore be supported by a thinner, more heavily doped drift layer, thereby reducing specific on-resistance and, hence, converter size and mass. Large-diameter substrates grown from the melt [18], controllable n-type doping with Si and Sn [10], and an intrinsic solar-blind absorption edge [19] strengthen the case.

Four constraints temper these advantages at the system level. First, the thermal conductivity of $\beta$-$Ga_2O_3$ is low and anisotropic (about 11–27 $W \cdot m^{-1} \cdot K^{-1}$, depending on crystal direction), roughly an order of magnitude below that of SiC [20]. In space, where heat is removed only by conduction to the structure and by radiation, the thermal margin narrows and susceptibility to electrothermal runaway during a single-event strike increases [21]. Second, effective p-type doping is lacking [22]. This excludes homojunction bipolar structures and p-type guard rings and forces field management to rely on field plates, trenches, high-resistivity implants, or NiO heterojunctions [23]. Each has its own radiation-sensitive interfaces. Third, there is no high-quality native gate oxide, so transistors use deposited dielectrics with high as-fabricated interface-trap densities [10]. Fourth, record blocking voltages are reported for small, individually optimized devices and do not establish yield, packaged reliability, or derated operation [24].

### *C. Subsystem Compatibility Map and Prospective Insertion Points*

Fig. 1(c) maps each satellite electronic function onto its radiation requirements. Filled circles mark primary requirements and open circles mark secondary or mission-dependent requirements across TID, DD, SEE, and spacecraft charging. TID is a primary requirement for every function except the solar-array interface, and SEE is a primary requirement for every function except the solar-array interface and payload detectors. DD is primary mainly for the solar-array interface and for optical sensors, whose responsivity and dark current depend directly on carrier lifetime and trap density [15], [21]. Charging is primary for the solar-array interface and for thermal, harness, and protection circuits, which connect directly to exposed surfaces and long cable runs [8].

The right-hand column assigns a prospective $\beta$-$Ga_2O_3$ role to each function, and green diamonds mark the credible insertion points: rectifiers and switches at the solar-array interface; protection switches in battery management; rectifiers and switches in power conditioning and distribution; kilovolt-class power devices in electric-propulsion PPUs; switch and high-voltage protection elements in thermal, harness, and protection circuits; and solar-blind ultraviolet sensing for attitude determination and payload detection [19], [21], [24]. Voltage capability alone justifies insertion only in propulsion PPUs and high-voltage protection; roles at the solar-array interface, in battery management, and in power distribution remain conditional on demonstrating an efficiency or radiation-margin advantage at modest voltage. Point-of-load conversion is assigned only a limited near-term role, since it competes directly with mature GaN and Si. Command and data handling, memory, and readout remain the domain of radiation-tolerant CMOS, and communications electronics are benchmarked against GaN and Si. The opportunity is therefore real but selective: $\beta$-$Ga_2O_3$ is a candidate for specific high-voltage and solar-blind functions, and its readiness must be demonstrated separately for each.

## **III. Radiation Failure Pathways in Satellite Electronics**

Radiation degrades electronics through three physically distinct pathways that differ in the initiating interaction, the damage left behind, and whether the outcome is recoverable. Fig. 2 traces each pathway from energy deposition, through trapped charge, defects, or transients, to parametric drift or destructive failure and, ultimately, loss of mission function. These pathways are well established for Si and $SiO_2$ [15], [16], [25]; their consequences for $\beta$-$Ga_2O_3$ are outlined below.

Conflating the three is the main source of overgeneralized claims of radiation hardness.

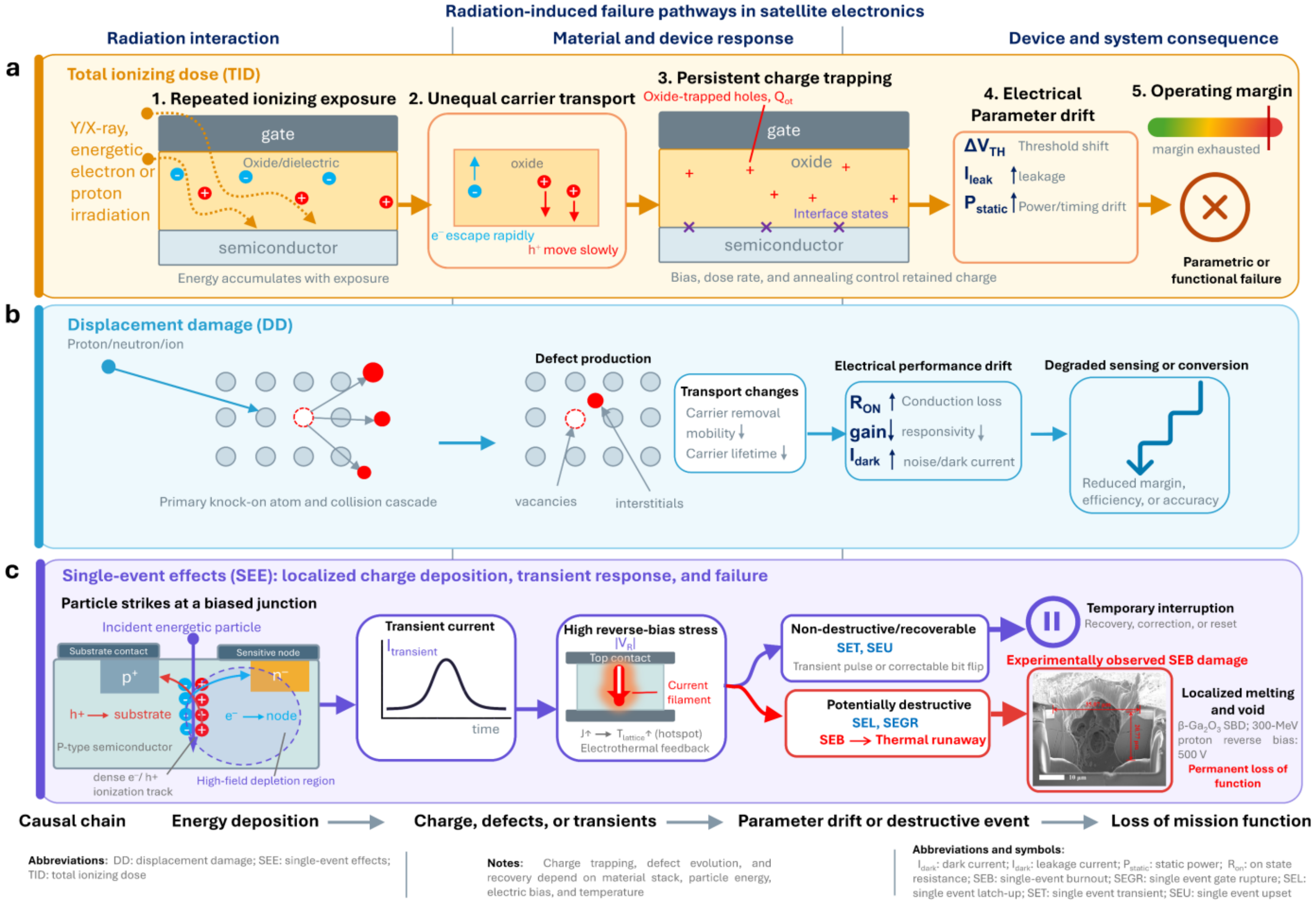

Fig. 2. Radiation-induced failure pathways in satellite electronics. (a) TID: repeated ionization produces oxide-trapped charge and interface states, leading to parameter drift and loss of operating margin. (b) DD: atomic collisions produce vacancies and interstitials that reduce carrier density, mobility, and lifetime. (c) SEE: localized charge deposition in a generic junction produces a transient current and, under high reverse bias, current filamentation and electrothermal feedback; outcomes range from recoverable SET/SEU to destructive SEL, SEGR, and SEB. SEM image adapted from Fig. 2(d) of Li *et al.* [26], with permission from AIP Publishing.

### *A. Total Ionizing Dose*

TID describes the cumulative effect of ionization by photons, electrons, or protons [Fig. 2(a)]. Repeated exposure generates electron–hole pairs in the gate dielectric and passivation layers. Electrons are swept out rapidly, whereas holes transport slowly and are partly captured near the dielectric–semiconductor interface, producing persistent oxide-trapped charge ($Q_{ot}$) and interface states [14], [25]. The resulting electrical drift appears as threshold-voltage shift, increased leakage current, and rising static power or timing drift, which progressively consume the operating margin until parametric or functional failure occurs. Bias, dose rate, temperature, and annealing govern the extent of charge retention [14], [25].

For $\beta$-$Ga_2O_3$, two features distinguish the TID problem. First, rectifiers without a gate dielectric still change under gamma irradiation, but not through ionization alone. Compton electrons produced by $^{60}Co$ gamma rays can displace lattice atoms, so part of the bulk carrier-concentration loss in such tests is displacement damage, whereas ionization acts mainly on surfaces, passivation layers, and interfaces [27]. Gamma-ray results on $\beta$-$Ga_2O_3$ rectifiers therefore combine TID and DD and should not be read as a pure TID response. Second, and more important for switches, transistors rely on deposited $Al_2O_3$, $SiO_2$, or $HfO_2$ gate stacks, so the dielectric and its interface, rather than the channel, are expected to set the TID limit [28].

### *B. Displacement Damage*

DD occurs when protons, neutrons, ions, or energetic electrons transfer enough momentum to displace lattice atoms [Fig. 2(b)]. A primary knock-on atom initiates a collision cascade that leaves vacancies and interstitials, which subsequently form electrically active complexes. These defects remove free carriers, reduce mobility, and shorten carrier lifetime [15]. In a rectifier, the consequences are increased on-resistance and conduction loss; in a photodetector, reduced responsivity or gain and increased dark current and noise. The end result is reduced efficiency, margin, or accuracy in power conversion and sensing.

High displacement threshold energies and strongly ionic bonding are frequently cited as the basis of intrinsic tolerance [21]. The relevant quantity, however, is not the displacement energy alone but the number of electrically active compensating defects produced per unit fluence, i.e., the carrier-removal rate (CRR) [29]. After a fluence $\Phi$, the fractional carrier loss in a drift layer with donor concentration $N_D$ is approximately $CRR \cdot \Phi/N_D$, as long as the loss is small. If CRR were independent of doping, the lightly doped drift layers that enable multi-kilovolt blocking would lose a larger fraction of their carriers, and become more resistive, for a given fluence than the more heavily doped layers of lower-voltage devices. In $\beta$-$Ga_2O_3$, however, CRR increases with donor concentration: for 20 MeV protons, it was about 400 $cm^{-1}$ at $3 \times 10^{16}$ $cm^{-3}$ but about 100 $cm^{-1}$ below $10^{16}$ $cm^{-3}$ [30]. How strongly the fractional loss depends on drift-layer doping therefore remains open, and blocking voltage and radiation tolerance should be co-designed and tested together rather than optimized separately.

### *C. Single-Event Effects*

SEE arise from the charge deposited by a single energetic particle striking a biased junction [Fig. 2(c)]. The ionization track is collected by the junction field within picoseconds, producing a transient current [16]. Under low electrical stress, the outcome is non-destructive and recoverable: a single-event transient (SET) or single-event upset (SEU), causing temporary interruption followed by recovery, correction, or reset. Under high reverse bias, the deposited charge can trigger impact ionization (avalanche multiplication) and current filamentation, and the resulting electrothermal feedback can drive a local hotspot to destruction. Potentially destructive outcomes include single-event latch-up (SEL), single-event gate rupture (SEGR), and SEB [26], [31], [32].

For $\beta$-$Ga_2O_3$ power devices, the absence of a parasitic p–n–p–n (thyristor) structure removes SEL as a credible mechanism, while SEGR remains a risk wherever a gate dielectric is present [32]. The absence of a p-type body also removes the parasitic bipolar burnout mechanism familiar from Si power MOSFETs [31]. Burnout nevertheless occurs: simulations attribute it to impact ionization and charge separation, accentuated by the very low hole mobility of $\beta$-$Ga_2O_3$ [32]. SEB is therefore the dominant concern for rectifiers. The inset of Fig. 2(c) shows experimentally observed SEB damage in a $\beta$-$Ga_2O_3$ Schottky barrier diode (SBD) irradiated with 300 MeV protons at 500 V reverse bias: localized melting has produced a void at the Schottky-contact edge, causing permanent loss of function [26]. The low thermal conductivity of $\beta$-$Ga_2O_3$ (about 11–27 $W \cdot m^{-1} \cdot K^{-1}$), [20] matters mainly after the strike. Within the first nanosecond, heat diffuses only tens of nanometers, so the initial peak temperature is set by the local power density and heat capacity. Once a current filament is sustained, from nanoseconds to microseconds, low thermal conductivity slows heat removal from the filament and strengthens the electrothermal feedback that leads to burnout [26].

## IV. Spacecraft Power Requirements and $\beta$-$Ga_2O_3$ Voltage Capability

### *A. Small-Spacecraft PMAD Products*

Fig. 3(a) plots commercial small-spacecraft PMAD products from a NASA compilation by maximum reported input voltage and peak output power [33]. The values come from manufacturer websites and datasheets, and the compilation is not exhaustive. Peak output power spans about 20 W for a 1U unit (Amun 1U) to about 7 kW for the highest-power units (HPIU-48V and EPS IV), a range of more than two orders of magnitude. Input voltage, however, never exceeds 70 V, and most units accept roughly 8–36 V. Traditional small-spacecraft architectures use an 8.2 V battery bus with 3.3 and 5 V rails, while newer GaN-based converters support 12, 28, and 50 V buses [33]. Power is therefore scaled by current rather than by voltage.

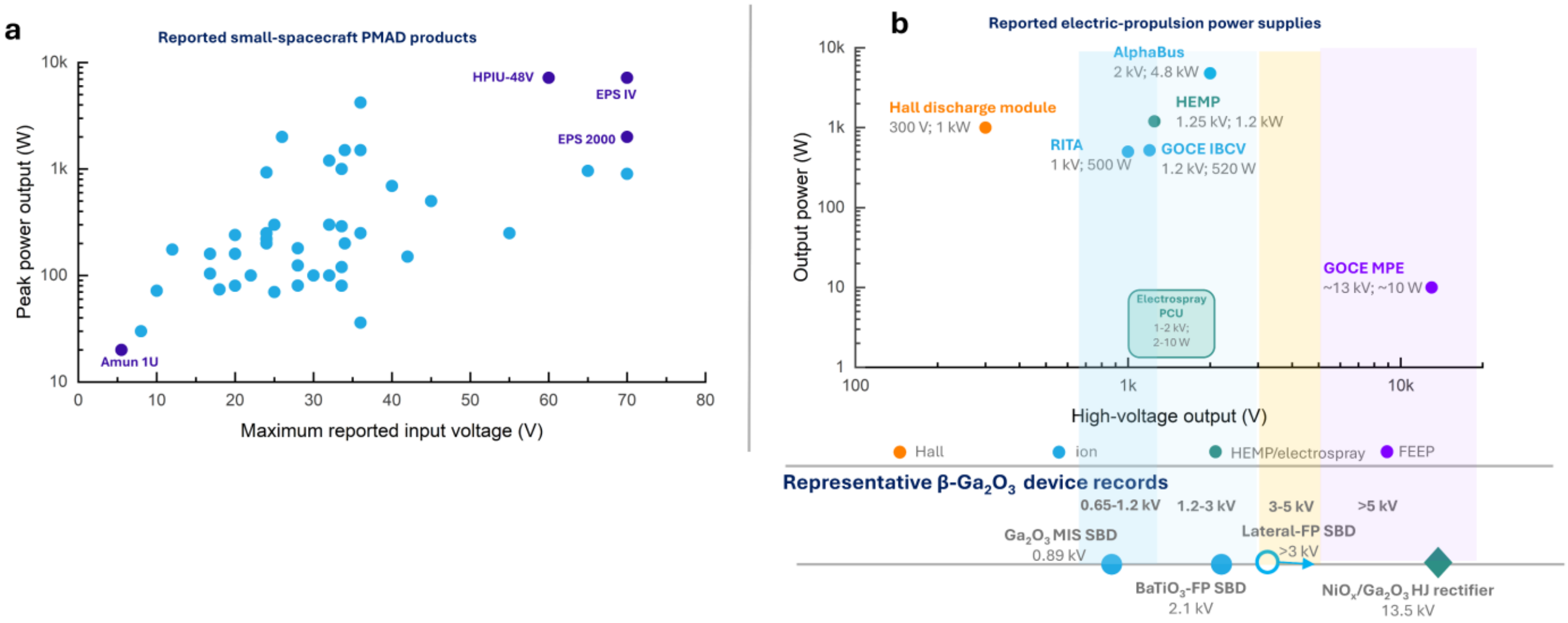

Fig. 3. Reported spacecraft power-electronics specifications and representative $\beta$-$Ga_2O_3$ voltage capabilities. (a) NASA-compiled small-spacecraft PMAD products by maximum reported input voltage and peak output power [33]. (b) Reported electric-propulsion power supplies by output voltage and output power [2], [3], [33], with four representative $\beta$-$Ga_2O_3$ device records shown in a voltage-aligned strip [34], [35], [36], [37]. Shaded regions indicate review-defined voltage windows.

The implication for $\beta$-$Ga_2O_3$ is direct. A switch or rectifier on a 28–70 V bus needs, after derating, a rating of at most a few hundred volts. Si, GaN, and SiC devices readily meet this requirement, at voltages far below the capability that motivates $\beta$-$Ga_2O_3$. Any case for $\beta$-$Ga_2O_3$ in PMAD must therefore rest on efficiency, power density, or radiation margin at modest voltage, and none of these has been demonstrated under space-relevant conditions in the literature reviewed here.

### *B. Electric-Propulsion Power Supplies*

Electric-propulsion supplies impose a different requirement (Fig. 3(b)). A Hall-thruster discharge module operates near 300 V and 1 kW. Gridded-ion and HEMP supplies operate at 1–2 kV: RITA at 1 kV and 500 W, the GOCE ion-beam supply (IBCV) at 1.2 kV and 520 W, a HEMP supply near 1.25 kV and 1.2 kW, and AlphaBus at 2 kV and 4.8 kW. At the low-power extreme, a miniaturized electrospray power and control unit delivers ±1 to ±2 kV at 2–10 W from a 5 V input with efficiency above 90%. A field-emission (FEEP) supply developed for GOCE (GOCE MPE) requires about 13 kV at roughly 10 W [2], [3], [33]. These supplies combine high step-up ratios with high output voltage, so the voltage stress falls mainly on the output rectifiers and on the transformer secondary or voltage multiplier. A kilovolt-class rectifier is therefore the most direct device-level insertion point.

### *C. Voltage Records, Application Windows, and Radiation-Derated Margin*

The strip beneath Fig. 3(b) aligns four representative $\beta$-$Ga_2O_3$ device records with the same voltage axis: a $Ga_2O_3$ metal–insulator–semiconductor (MIS) SBD at 0.89 kV [34], a $BaTiO_3$ field-plated SBD at 2.1 kV [35], a lateral field-plated SBD exceeding 3 kV [36], and a $NiO_x/Ga_2O_3$ heterojunction rectifier at 13.5 kV [37]. The shaded regions mark four review-defined voltage windows: 0.65–1.2 kV, 1.2–3 kV, 3–5 kV, and above 5 kV. The 300 V Hall module lies below the lowest window. The 0.65–1.2 kV window covers the lower-voltage ion supplies (RITA at 1 kV and IBCV at 1.2 kV). The 1.2–3 kV window covers the higher-voltage ion and HEMP supplies and most of the electrospray output range. No reported supply falls in the 3–5 kV window, and the window above 5 kV is relevant only to FEEP-class supplies.

Three conclusions follow. First, the PMAD domain of Fig. 3(a) lies one to two orders of magnitude below every $\beta$-$Ga_2O_3$ record, so voltage provides no argument there. Second, the propulsion windows overlap the lower records directly, so a rectifier with a nominal rating of 1.2–3 kV would address most ion and electrospray output stages. Third, radiation erodes this margin. The SEB data reviewed in Section VII-C show destructive failure at about 36–48% of the measured breakdown voltage in the two devices for which breakdown was reported. If a comparable fraction applied to kilovolt designs, a 2 kV propulsion rectifier would require a measured breakdown voltage of roughly 4.2–5.6 kV before conventional derating.

Component breakdown voltage must also not be equated with converter output voltage. High-voltage power processing units (PPUs) use transformer isolation, multistage rectification, voltage multipliers, and series stacking, so each device sees only a fraction of the output. Topology therefore sets the required device rating, the number of series elements, and the number of sites exposed to single-event strikes. Device development must likewise be co-designed with packaging and heat removal. Laboratory breakdown records rely on cooling conditions that do not transfer to vacuum, and high-voltage packages in vacuum introduce partial-discharge and charging risks that, to our knowledge, the device literature has not yet addressed.

## V. Experimental Evidence Landscape

### *A. Curated Corpus and Its Growth*

To assess the radiation evidence systematically, we conducted a structured literature search of the Web of Science Core Collection, Scopus, and IEEE Xplore, supplemented by Google Scholar and by backward and forward citation tracking. We searched for experimental studies of radiation effects in $\beta$-$Ga_2O_3$ materials, test structures, and devices published from January 1, 2016 through July 31, 2026. The core query combined (“$\beta$-$Ga_2O_3$” OR “beta-$Ga_2O_3$” OR “$Ga_2O_3$” OR “gallium oxide”) with (radiat* *OR irradiat** OR “total ionizing dose” OR “displacement damage” OR “single event*” OR SEE OR SEB OR SEGR OR SEL OR “gamma ray*” OR “x-ray*” OR “electron irradiation” OR “proton irradiation” OR “neutron irradiation” OR “alpha irradiation” OR “heavy ion*” OR “fission fragment*”), and was adapted to the syntax of each database (full strings in the Supplementary Methods). Google Scholar was searched with simpler supplementary queries, for example “$Ga_2O_3$” with “proton irradiation” or “single-event burnout”. The searches were last run in July 2026; to preserve the prespecified evidence window, records published after July 31, 2026 were excluded. We included peer-reviewed journal articles and full conference papers that reported the irradiation of $\beta$-$Ga_2O_3$ materials, epilayers, test structures, or devices, along with at least one experimentally measured material, electrical, or optoelectronic response. We excluded reviews, modeling-only studies, irradiation used solely for implantation or material processing, studies without a separately identifiable $\beta$-$Ga_2O_3$ response, and duplicate reports. The corpus comprises 45 papers containing 49 radiation-specific exposure records. The distinction matters because a single paper may report multiple exposures, while multiple papers may analyze the same exposure. Fig. 4(a) and 4(b) count exposure records, so their totals exceed the number of unique papers, whereas the indicators in Fig. 4(c) and 4(d) were assessed at the paper level and counted only when explicitly reported. For each record, we extracted the radiation source and energy, fluence or dose, test article, irradiation bias and temperature, dosimetry convention, measured endpoints, and highest level of hardware integration [29], [38], [39], [40].

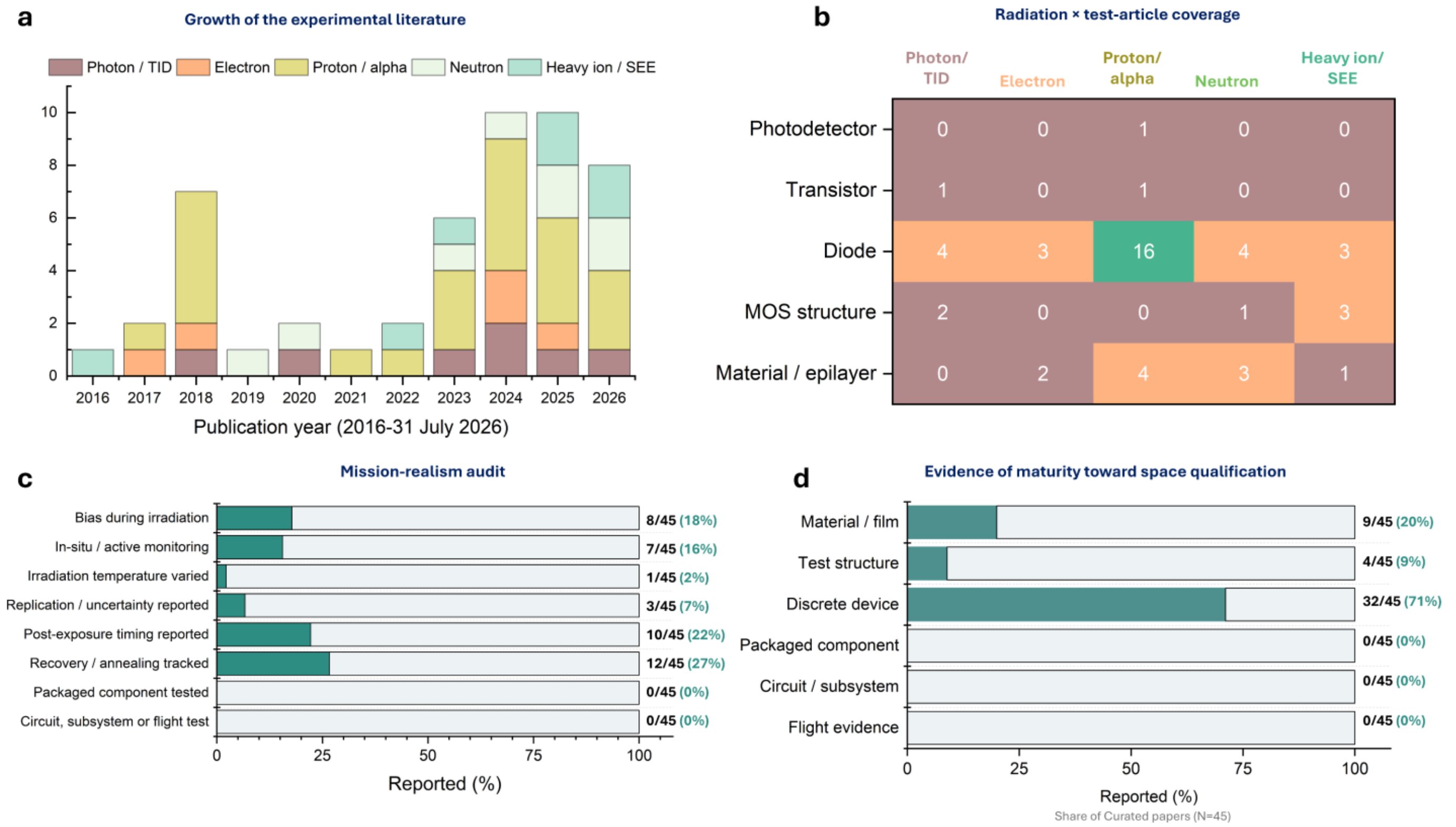

Fig. 4. Experimental coverage and qualification gaps in $\beta$-$Ga_2O_3$ radiation research (45 papers, 49 exposure records, 2016–July 31, 2026). (a) Annual growth of exposure records by radiation type. (b) Radiation type versus test article. (c) Fraction of papers reporting mission-realistic experimental elements. (d) Highest hardware maturity demonstrated in each paper.

Fig. 4(a) shows the annual distribution of records. Activity was sparse at first, with one record each in 2016 and 2017, followed by a cluster of seven records in 2018 dominated by proton and alpha studies of rectifiers. Activity stayed low through 2022, at one or two records per year, before accelerating to six records in 2023, ten in each of 2024 and 2025, and eight in the first seven months of 2026. The growth since 2023 is spread across all five radiation types, with neutron and heavy-ion/SEE studies contributing 11 of the 34 records.

### *B. Coverage by Radiation Source and Test Article*

Fig. 4(b) cross-tabulates the 49 records by radiation source and test article. Diodes account for 30 records and are the only test article examined with every radiation type: 4 photon/TID, 3 electron, 16 proton/alpha, 4 neutron, and 3 heavy-ion/SEE records. Material and epilayer studies contribute 10 records, metal–oxide–semiconductor (MOS) structures 6, transistors 2, and photodetectors only 1. By source, proton/alpha exposures dominate with 22 records, followed by neutron (8), photon/TID (7), heavy-ion/SEE (7), and electron (5). Transistors and photodetectors, the device classes most relevant to switching converters and solar-blind payloads, are thus represented by only three records in total [41].

### *C. Mission-Realism Audit*

Fig. 4(c) reports the fraction of the 45 papers that include the elements needed for mission-relevant interpretation. Only 8 papers (18%) applied bias during irradiation, even though SEB, field-dependent carrier removal, and interfacial TID all depend on bias. In situ or active monitoring was reported in 7 papers (16%), and irradiation temperature was varied in only 1 (2%), despite the strong temperature dependence. Replication or measurement uncertainty was reported in 3 papers (7%), post-exposure measurement timing in 10 (22%), and recovery or annealing in 12 (27%). No paper tested a packaged component, and none tested a circuit, subsystem, or flight article [42], [43], [44].

### *D. Maturity Toward Space Qualification*

Fig. 4(d) classifies each paper by the highest level of hardware maturity demonstrated. Discrete devices, including diodes, transistors, and the single photodetector study, are the frontier for 32 papers (71%), material or film studies for 9 (20%), and test structures for 4 (9%). No paper reached the packaged-component, circuit or subsystem, or flight level. The evidence base is therefore concentrated at the bare-device level, mostly unbiased, at a single irradiation temperature, and rarely replicated.

## **VI. Defect-Mediated Radiation Response and Recovery**

### *A. Carrier-Removal Rates*

The carrier-removal rate (CRR) is the reduction in free-carrier concentration per unit particle fluence, conventionally expressed in $cm^{-1}$ and extracted from capacitance–voltage (C–V) profiles before and after irradiation. Because the C–V measurement averages over the probed depletion depth, CRR values are directly comparable only when probed depths, doping, and measurement timing are similar [29], [38], [39], [40], [43].

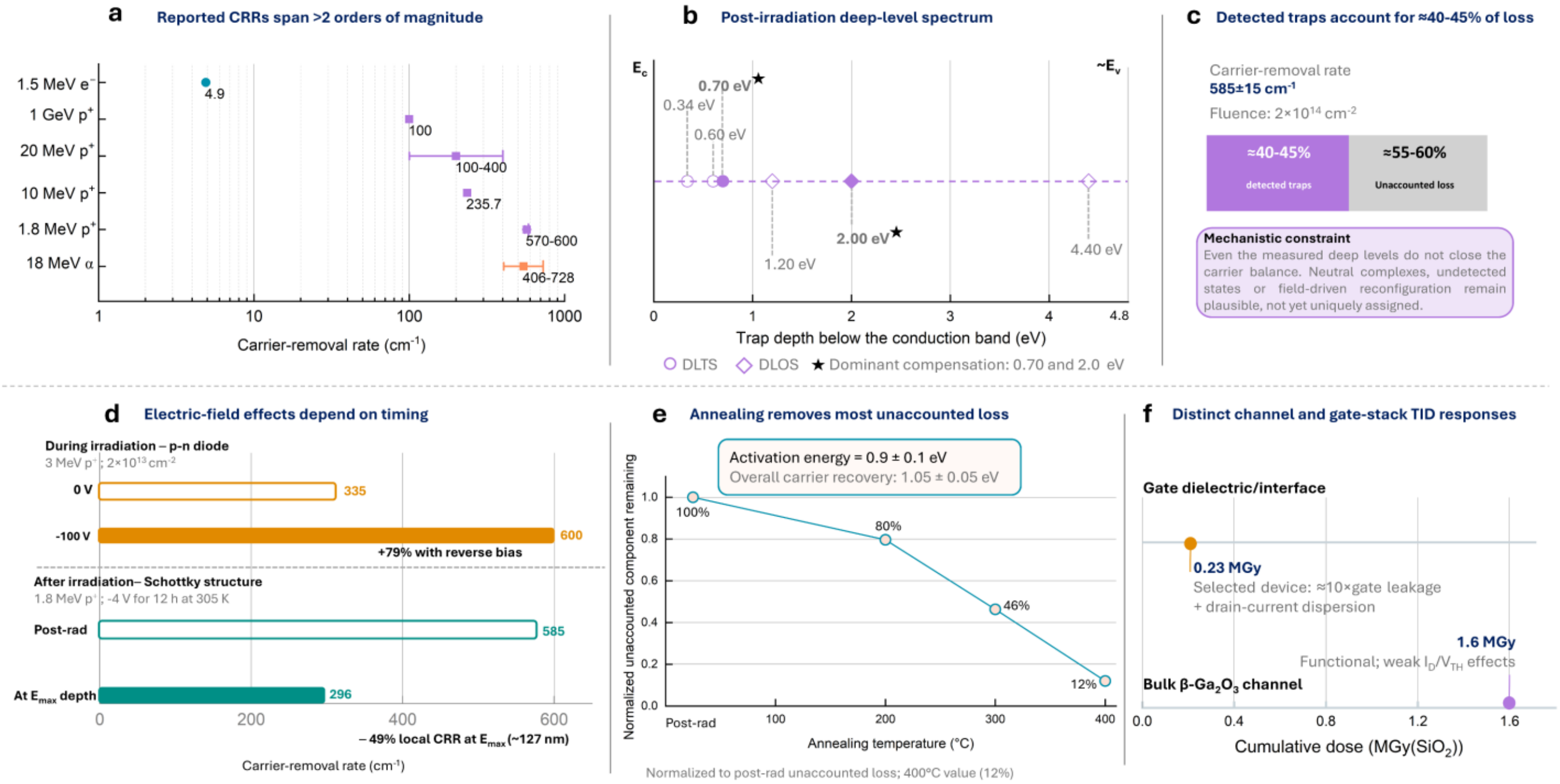

Fig. 5. Defect-mediated radiation response and recovery in $β-Ga_2O_3$. (a) Reported carrier-removal rates for electron, proton, and alpha irradiation [29], [30], [38], [39], [40], [43]. (b) Deep-level spectrum after 1.8 MeV proton irradiation (DLTS and DLOS); stars mark dominant compensating levels [43]. (c) Detected traps account for about 40–45% of carrier loss [43]. (d) Effect of electric field during [42] and after [43] irradiation on carrier removal. (e) Thermal annealing of the unaccounted carrier-loss component [43]. (f) Distinct TID responses of the gate dielectric/interface and bulk channel [28].

Fig. 5(a) shows that reported CRRs span more than two orders of magnitude. The lowest value, about 4.9 $cm^{-1}$, was obtained for 1.5 MeV electrons [38] which transfer little energy to lattice atoms and therefore produce few displacements per unit fluence. Protons yield much higher values: about 100 $cm^{-1}$ for 1 GeV protons [30], 100–400 $cm^{-1}$ for 20 MeV protons [30], 235.7 $cm^{-1}$ for 10 MeV protons [39], and 570–600 $cm^{-1}$ for 1.8 MeV protons [43]. Alpha particles at 18 MeV produce 406–728 $cm^{-1}$ [29], [40]. The general increase in CRR with particle mass and with decreasing proton energy is consistent with the larger fraction of energy lost to nuclear rather than electronic stopping. The spread among proton studies at similar energies, however, also reflects differences in material, donor concentration, probed depth, fluence range, and the delay between irradiation and measurement, so single CRR values should not be compared across studies without these qualifiers.

## *B. Deep-Level Spectrum and the Unaccounted Carrier Loss*

Fig. 5(b) shows the deep-level spectrum measured after 1.8 MeV proton irradiation by deep-level transient spectroscopy (DLTS) and deep-level optical spectroscopy (DLOS). DLTS resolves states at $E_C - 0.34$, $E_C - 0.60$, and $E_C - 0.70$ eV, and DLOS resolves deeper states at $E_C - 1.20$, $E_C - 2.00$, and $E_C - 4.40$ eV. The $E_C - 0.70$ eV and $E_C - 2.00$ eV levels are identified as the dominant compensating centers [43]and have been tentatively associated with a gallium divacancy complex and a $2V_{Ga}–Ga_i$ complex, respectively; these assignments are not yet confirmed. Independent studies using 18 MeV alpha particles and 20 MeV protons report the related $E2*$ level near $E_C - 0.75$ eV and a deeper state near $E_C - 1.35$ eV, confirming that several vacancy-related complexes lie within a few tenths of an electron volt of one another [29], [40], [43].

The central quantitative result is shown in Fig. 5(c). For the same material, irradiated to $2 × 10^{14}$ $cm^{-2}$ with a CRR of $585 ± 15$ $cm^{-1}$, the combined concentration of all detected traps accounts for only about 40–45% of the measured carrier loss; the remaining 55–60% is unaccounted for. Furthermore, trap introduction lags carrier removal during irradiation [43]. An earlier study of HVPE-grown films irradiated with 18 MeV alpha particles and 20 MeV protons reached a consistent conclusion: the measured carrier-removal rates were close to the theoretical vacancy production rates, whereas the concentrations of the major electron and hole traps were much lower [29]. Several explanations remain plausible but unassigned: complexes between vacancies and shallow donors, which were proposed to remove carriers without producing a detectable deep level [29]; hydrogen-related defects, which have been proposed to passivate gallium vacancies [45]; deep states not captured by the measurement windows; and field-driven defect reconfiguration. Until this balance is closed, the identity of the dominant compensating defect cannot be settled by deep-level spectroscopy alone.

### *C. Electric-Field and Timing Effects*

Fig. 5(d) shows that the electric field influences carrier removal both during and after irradiation. During irradiation of $NiO_x/\beta\text{-}Ga_2O_3$ p–n diodes with 3 MeV protons, applying a −100 V reverse bias increased the CRR from 335 to 600 $cm^{-1}$, a 79% increase at the same fluence, which the authors attributed to field-enhanced secondary damage; field-assisted defect migration or charge-state-dependent defect formation may also contribute. In a separate study of Schottky diodes irradiated with 1.8 MeV protons [43], the devices were stressed after irradiation at −4 V for 12 h at 305 K. The post-irradiation CRR of 585 $cm^{-1}$ fell to an effective local value of 296 $cm^{-1}$ at the depth of maximum field (about 127 nm), a 49% reduction indicating field-driven, permanent carrier recovery. The apparent activation energy for this recovery decreases with increasing field, consistent with field-lowered defect-migration barriers [42], [43].

These results have two practical consequences. An unbiased irradiation test may underestimate the damage a device sustains under operating bias, and a device measured hours after irradiation or after sitting under bias may appear partially recovered. Bias during irradiation and the timing of post-exposure measurements must therefore be reported for any CRR to be interpreted.

### *D. Thermal Annealing of the Unaccounted Loss*

Fig. 5(e) tracks the unaccounted carrier-loss component through isochronal annealing. Normalized to its post-irradiation value, it remains at 80% after 200 °C, falls to 46% after 300 °C, and reaches 12% after 400 °C. A first-order kinetic model yields an activation energy of $0.9 \pm 0.1$ eV for this component, compared with $1.05 \pm 0.05$ eV for overall carrier recovery. The individual DLTS traps anneal with distinct activation energies between about 0.3 and 0.85 eV [39], [40], [43].

Two conclusions follow. First, most of the unaccounted component is thermally removable, but only at temperatures far above realistic junction temperatures in flight, so in-orbit annealing will be limited. Second, recovery of carrier concentration does not imply recovery of the full defect population: earlier 10 MeV proton studies found that about half of the removed carriers returned after 300 °C annealing while deep-level damage and reduced diffusion length persisted [39]. A device that appears recovered in C–V measurements may still show degraded lifetime or leakage.

### *E. Contrasting Bulk-Channel and Gate-Stack TID Responses*

Fig. 5(f) separates the TID response of the bulk channel from that of the gate dielectric and interface in $\beta\text{-}Ga_2O_3$ metal–oxide–semiconductor field-effect transistors (MOSFETs) irradiated with $^{60}Co$ gamma rays. The bulk channel remained functional to 1.6 MGy($SiO_2$), with only weak effects on drain current and threshold voltage. The gate stack, by contrast, degraded at 0.23 MGy($SiO_2$), where a selected device showed about a tenfold increase in gate leakage together with drain-current dispersion attributed to interface charge trapping [28].

This contrast is the central TID result for $\beta\text{-}Ga_2O_3$. The bulk material absorbs more than a megagray with little change, supporting the material-level tolerance claim, but the gate stack fails first and at a dose roughly seven times lower. Bulk displacement damage and interfacial TID damage also differ in their test requirements: the former depends mainly on particle type, energy, and fluence, although bias during irradiation can raise the CRR and is only partially reversed by annealing, whereas the latter depends on bias and dose rate and can recover on the timescale of the measurement. A qualification program that tests only one mechanism validates only one failure mode.

## **VII. Device Degradation and Failure Boundaries**

### *A. Parametric Endpoints After Particle Irradiation*

Fig. 6(a) compares selected device endpoints after particle irradiation; each normalized to its pristine value. The most severe change is in the on/off ratio of rectifiers irradiated with 1.5 MeV electrons to $1.43 \times 10^{16}$ $cm^{-2}$, which fell to about 0.2% of its initial value, with conductance falling below 1%. In $Ni/\beta\text{-}Ga_2O_3$ SBDs irradiated with 5 MeV protons to $1 \times 10^{13}$ $cm^{-2}$, a roughly 50% reduction in net carrier concentration lowered the forward current to about 10% of its initial value; the Schottky contact itself was not the primary cause. The reduced carrier concentration also lowered the drift-region field, and breakdown voltage increased by about two to four times, so irradiation made the diode block more and conduct less. In p-NiO/n-$Ga_2O_3$ heterojunction rectifiers irradiated with 1.1 MeV protons to $2 \times 10^{13}$ $cm^{-2}$, forward conductance fell to 25.3% of its initial value. The heterojunctions also exhibited a greater net donor loss than comparable SBDs, partly attributed to damage in the NiO layer and at the heterointerface. Minority-carrier diffusion length in rectifiers irradiated with 10 MeV protons to $1 \times 10^{14}$ $cm^{-2}$ was retained at 92.6% [38], [39], [46], [47].

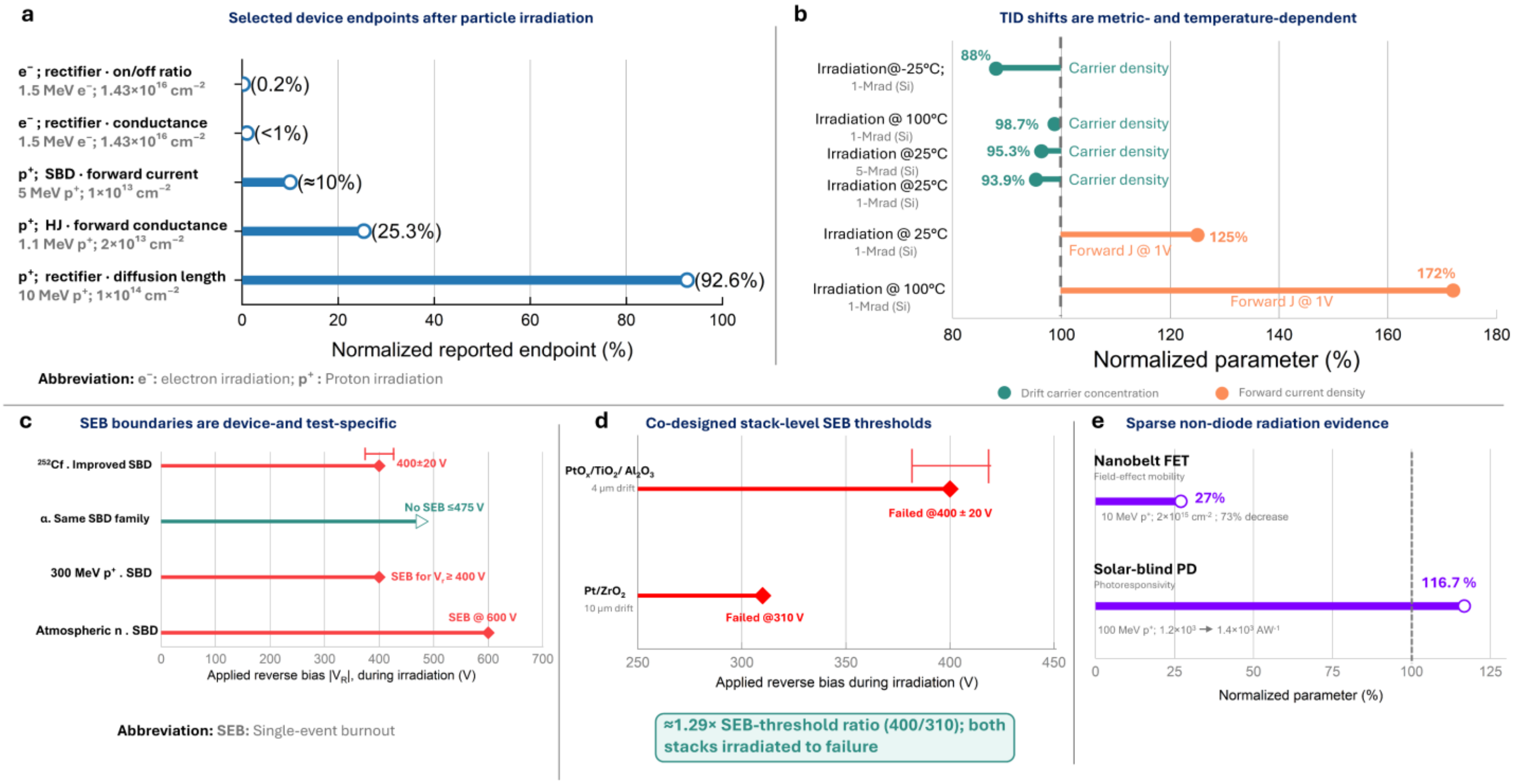

Fig. 6. Radiation-induced parametric changes and failure boundaries in $\beta$-$Ga_2O_3$ devices. (a) Normalized device endpoints after electron and proton irradiation [38, p. 10], [39], [46], [47]. (b) Temperature- and metric-dependent shifts after $\gamma$-ray TID exposure; 100% represents the pristine value [27], [44]. (c) Reported SEB boundaries (filled) and right-censored survival limits (open) under reverse bias [48], [49], [50]. (d) Co-designed stacks under $^{252}Cf$: failure at 310 V versus 400 ± 20 V, an SEB-threshold ratio of about 1.29 [26]. (e) Representative radiation responses of a nanobelt FET [41]and a solar-blind photodetector [51].

Two points follow. Under displacement damage, rectifiers degrade primarily through loss of conduction efficiency rather than loss of blocking capability. In the one direct comparison available [47], the NiO/$Ga_2O_3$ heterojunction, the architecture behind the highest blocking voltages in Fig. 3, was also the more radiation-sensitive rectifier configuration.

## *B. Temperature- and Metric-Dependent TID Shifts*

Fig. 6(b) shows that TID shifts in $\beta$-$Ga_2O_3$ SBDs depend on both irradiation temperature and the metric examined. For devices irradiated with gamma rays to 1 Mrad (Si) at 50 rad (Si)/s under 100 V reverse bias, the drift-layer carrier concentration fell to 88% of its pristine value when irradiated at −25 °C, to 93.9% at 25 °C, and to 98.7% at 100 °C. Because Compton electrons from $^{60}Co$ also cause displacement damage, these carrier-concentration changes may include a DD contribution (Section III-A). In separate devices irradiated at 25 °C to 5 Mrad (Si), the carrier concentration was retained at 95.3%; the higher retention than at 1 Mrad was attributed to radiation annealing, although the two values were obtained from different devices. The forward current density at 1 V increased in the opposite direction, reaching 125% after irradiation at 25 °C and 172% at 100 °C, while the Schottky barrier height and ideality factor changed by only a few percent. Low-frequency-noise measurements indicated greater interface-trap generation at low temperature, consistent with in situ annealing at elevated temperature [27], [44]. For comparison, 1 Mrad (Si) = 0.01 MGy (Si), so these SBD doses are roughly 5–160 times lower than the MOSFET doses in Section VI-E; because the MOSFET doses are quoted in $SiO_2$ rather than Si, the comparison is approximate.

These data carry two implications for qualification. Room-temperature tests do not bound the cold phases of a mission, so cold irradiation should be included. In addition, carrier concentration and forward current can shift in opposite directions in the same device, so a single "percentage degradation" figure is not a sufficient endpoint.

## *C. SEB Boundaries and Right-Censored Survival Limits*

Fig. 6(c) compiles reported SEB boundaries for $\beta$-$Ga_2O_3$ SBDs under reverse bias. Filled markers denote observed failure; open markers denote right-censored survival limits, i.e., biases at which no failure occurred. Under $^{252}Cf$ fission-fragment exposure, an improved SBD design failed at 400 ± 20 V, whereas alpha-particle exposure of the same SBD family produced no SEB up to 475 V. Both are screening sources rather than qualification environments: alpha particles have a low LET, and fission fragments have a short range and a broad LET spectrum, whereas standard SEB testing uses accelerator heavy ions with sufficient range [31]. Low-energy heavy-ion irradiation has also induced SEB in $\beta$-$Ga_2O_3$ Schottky diodes [32]. Under 300 MeV protons, SBDs with a breakdown voltage of 825 V survived 300 V to $1 \times 10^{13}$ $cm^{-2}$ but failed at 400 V and 500 V, with the time to failure decreasing from 38 to 26 s as the bias increased. A 300 MeV proton has an LET in $Ga_2O_3$ of only about $2.5 \times 10^{-3}$ $MeV \cdot cm^2/mg$; failure is attributed to secondary Fe, Co, and Ni recoils with LET near 17 $MeV \cdot cm^2/mg$, the spallation mechanism established for SiC. Simulations indicate that the lattice temperature at the Schottky edge exceeds the melting point of $Ga_2O_3$ within about 0.6 ns, and cross sections show molten voids extending about 20 µm into the device, beyond the epitaxial layer. Under atmospheric neutrons, which are relevant mainly to avionics and ground systems, SBDs failed at 600 V due to a sudden loss of blocking capability, again at the Schottky-junction edge [26], [49], [50], [52].

Three cautions govern the interpretation of these data. First, survival points carry no information about where the threshold lies and must not be averaged with failure points. Second, the thresholds were obtained with different device designs, drift layers, contact metallurgies, junction areas, and particle spectra, so they are not measurements of a single quantity and are therefore plotted as separate boundaries. Third, in the two devices with a reported breakdown voltage, failure occurred well below it: at about 45% (310 V of about 688 V) for the $Pt/ZrO_2$ diodes under $^{252}Cf$, and between 36% and 48% for the 825 V device, which survived 300 V and failed at 400 V under protons. In both cases, damage was localized at the contact periphery. The limitation is thus one of field management and heat removal at the device edge rather than a bulk material property.

### *D. Co-Designed Stacks and SEB Threshold Improvement*

Fig. 6(d) isolates the role of device design. Under $^{252}Cf$ irradiation, diodes with Pt Schottky contacts, $ZrO_2$ field plates, and a 10 µm drift layer (breakdown voltage about 688 V) failed at 310 V, approximately 45% of their breakdown voltage. Diodes with $PtO_x$ contacts, composite $TiO_2/Al_2O_3$ field plates, and a thinner 4 µm drift layer failed at $400 \pm 20$ V. The authors attribute this improvement of about 30%, achieved despite the thinner drift layer, to the higher $PtO_x$ barrier and the high-permittivity field plate, which redistribute the edge field [49].

Because both designs were irradiated to failure, the ratio $400/310 \approx 1.29$ (about 1.23–1.35 within the $\pm 20$ V uncertainty) is a measured improvement. It is nonetheless confounded: the two stacks differ in contact metal, field-plate dielectric, drift-layer thickness, and breakdown voltage, so the gain cannot be assigned to any single change. Isolating each contribution requires split-lot devices tested to destruction under a controlled-LET heavy-ion beam. The result still shows that contact and termination co-design is an effective lever on SEB and should be treated as part of radiation hardening rather than only as a breakdown-voltage optimization.

### *E. Transistors and Solar-Blind Photodetectors*

Fig. 6(e) summarizes the sparse radiation evidence for devices other than diodes. In exfoliated $\beta$-$Ga_2O_3$ nanobelt field-effect transistors irradiated with 10 MeV protons to $2 \times 10^{15}$ $cm^{-2}$, field-effect mobility fell to 27% of its pristine value (a 73% decrease), accompanied by a positive threshold-voltage shift; the on/off ratio was maintained, and degradation occurred mainly in the channel rather than at the contacts. Because an exfoliated nanobelt is only a few hundred nanometers thick, its channel response is dominated by surface and near-surface defects. Together with the gate-stack results of Section VI-E, these data suggest that the surface and interface regions that control a field-effect transistor degrade far earlier than the bulk [28], [41].

For a solar-blind photodetector irradiated with 100 MeV protons, photoresponsivity rose from about $1.2 \times 10^3$ to $1.4 \times 10^3$ A/W, or roughly 117% of its pristine value [51]. An increase in responsivity after irradiation is consistent with defect-assisted photoconductive gain, but it may be accompanied by slower response and higher dark current, which would degrade detection performance even as responsivity rises. With a single photodetector record in the corpus (Fig. 4(b)), no trend can yet be established for the device class that is arguably closest to flight.

## VIII. Evidence-Gated Pathway to Space-Qualified $\beta$-$Ga_2O_3$ Electronics

### *A. Sequential Readiness Gates*

Fig. 7 proposes six sequential readiness gates, each of which retains all preceding evidence. G0 (mission) defines the orbit, bias, and duty cycle, from which TID, DD fluence, and the LET spectrum follow; exiting G0 yields mission-specific requirements. G1 (device) requires reproducible devices with controls and quantified uncertainty, rather than isolated champion results. G2 (radiation) requires radiation-bounded performance across TID, DD, and SEE under mission-relevant bias and temperature. G3 (package) requires that the packaged component remain application-valid against the relevant power or sensing metric. G4 (subsystem) and G5 (flight) require integrated survival of the package and circuit, first in a representative converter or detector chain and then in orbit.

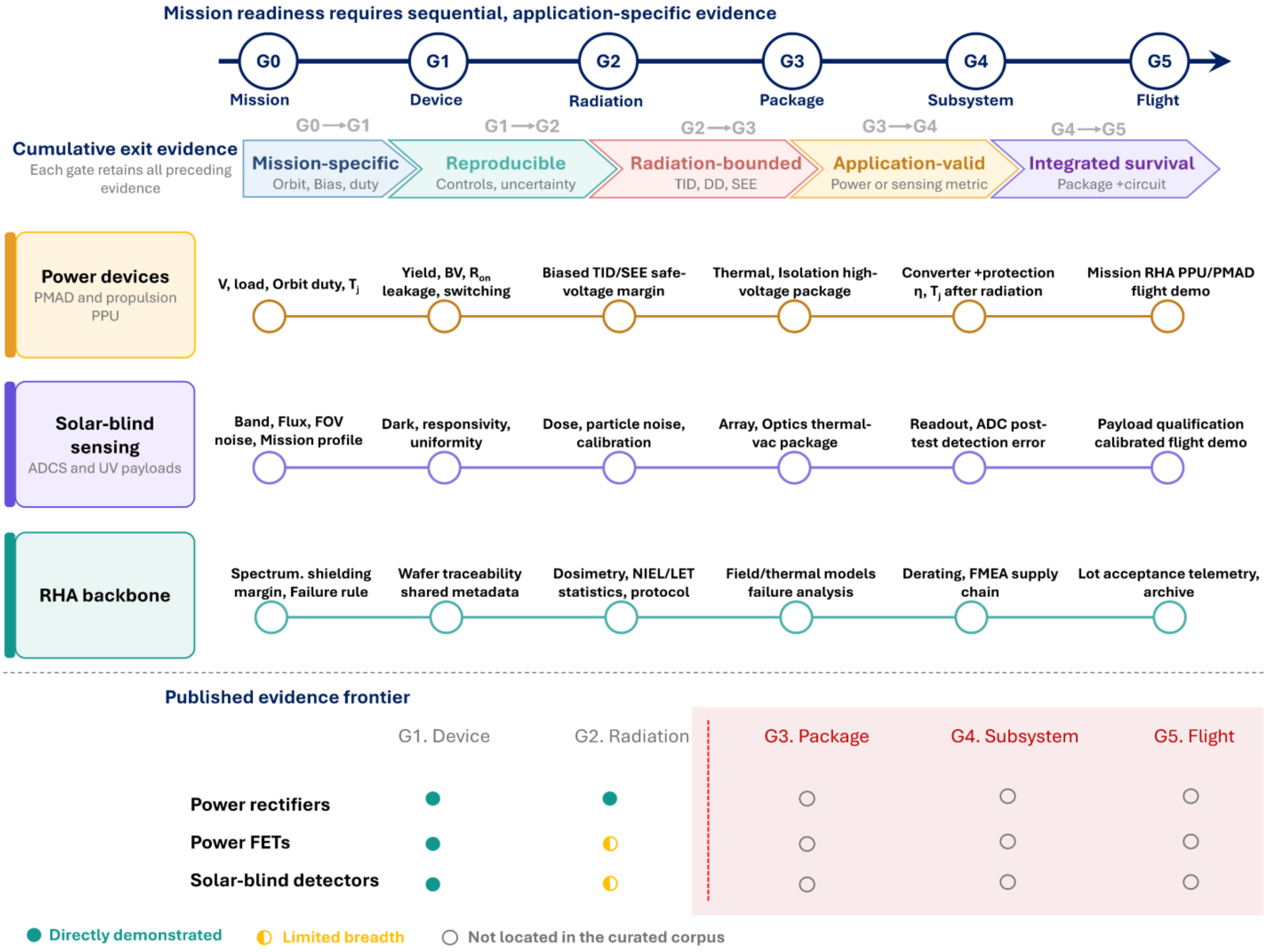

Fig. 7. Evidence-gated pathway to space-qualified $\beta$-$Ga_2O_3$ electronics. Sequential gates from mission definition (G0) to flight demonstration (G5) with cumulative exit evidence for power devices, solar-blind sensing, and the RHA backbone. The lower matrix summarizes the published evidence frontier; filled, half-filled, and open circles indicate direct evidence, limited breadth, and evidence not located in the curated corpus, respectively.

### *B. Application-Specific Evidence Tracks*

The gates are applied along two application tracks supported by a common radiation-hardness-assurance backbone. For power devices in PMAD and propulsion PPUs, G0 specifies voltage, load, orbit duty, and junction temperature; G1 requires yield, breakdown voltage, on-resistance, leakage, and switching statistics; G2 requires biased TID, DD, and SEE testing to establish a safe-voltage margin and the on-resistance after displacement damage; G3 requires thermal, isolation, and high-voltage package qualification; G4 requires converter and protection testing, including efficiency and junction temperature after irradiation; and G5 culminates in a radiation-hardness-assured PPU or PMAD flight demonstration.

For solar-blind sensing in attitude-determination and ultraviolet payloads, G0 specifies band, flux, field of view, noise, and the mission profile; G1 requires dark current, responsivity, uniformity, and speed; G2 requires dose- and particle-dependent noise and calibration data; G3 requires array, optics, and thermal-vacuum package testing; G4 requires readout and analog-to-digital conversion with post-test detection error; and G5 requires payload qualification and a calibrated flight demonstration.

The radiation-hardness-assurance (RHA) backbone supports both tracks. It begins with the environment spectrum, shielding margin, and failure rule (G0); continues with wafer traceability and shared metadata (G1); dosimetry, NIEL and LET normalization, statistics, and test protocols (G2); field and thermal models with failure analysis (G3); derating, failure-mode-and-effects analysis, and supply-chain control (G4); and lot acceptance, telemetry, and data archiving (G5).

### *C. Published Evidence Frontier*

The lower matrix of Fig. 7 places the current literature on this pathway. Power rectifiers have direct evidence at both G1 and G2, although G1 is only partly met, because only 3 of the 45 papers report replication or measurement uncertainty. Power FETs and solar-blind detectors have only limited breadth at both G1 and G2, reflecting the two transistor records and single photodetector record in the corpus. No evidence was located at G3, G4, or G5 for any device class, consistent with the absence of packaged, circuit-level, and flight testing in Fig. 4(d).

### *D. Near-Term Experiments and Credible First Missions*

The gaps identified above point to four high-value experiments: heavy-ion SEB and SEGR testing at controlled LET on vertical rectifiers designed for 1.2–3 kV, comparing termination designs and irradiating to failure; biased, low-dose-rate TID and heavy-ion SEB testing of MOSFETs with different gate dielectrics; proton and TID testing of solar-blind detectors that report responsivity, dark current, rejection ratio, and speed together; and temperature-controlled irradiations bracketing the mission range. Each should report bias, temperature, dosimetry convention, and post-exposure timing, and should be replicated across devices.

The most credible first missions avoid primary power. A solar-blind ultraviolet detector on a hosted payload or CubeSat offers low mission consequence and high scientific return. A kilovolt rectifier in a low-power electrospray supply, where series stacking and current limiting can contain a single failure, is the most plausible first power-electronics insertion. Success in these roles would establish the flight heritage needed for higher-consequence propulsion and power-distribution applications.

## IX. Conclusion

$\beta$-$Ga_2O_3$ has a strong case for selected space functions: its critical field and native substrates enable kilovolt rectifiers with thin drift layers, its absorption edge provides intrinsic solar-blind detection, and its bulk lattice tolerates megagray-level ionizing doses with little change. These properties do not make $\beta$-$Ga_2O_3$ inherently radiation-hard. Displacement damage removes carriers at rates spanning more than two orders of magnitude; only about 40–45% of the lost carriers are traced to detected deep levels, and recovery depends on field, timing, and temperature. Gate stacks fail at ionizing doses several times lower than the bulk channel, and SEB occurs at about 36-48% of the measured breakdown voltage in the diodes for which it was reported, with contact and field-plate co-design raising the SEB threshold by about 30%. When matched against reported spacecraft power requirements, the voltage capability of $\beta$-$Ga_2O_3$ is relevant to electric propulsion output stages rather than to low-voltage power distribution. Of 45 curated papers, fewer than one in five applied bias during irradiation, and none tested a packaged component, subsystem, or flight article. Readiness must therefore be demonstrated application by application through the evidence-gated pathway proposed here, and the experiments required to advance it are within reach of existing facilities.

## Acknowledgement

The authors acknowledge the support from the High Tech West (HTW) award at the University of Utah, the Pilot Funding through the HCI/Engineering Innovation in Cancer Engineering (ICE) Partnership Seed Grants, the University of Utah start-up fund, and PIVOT Energy Accelerator Grant U-7352FuEnergyAccelerator2023. The authors used AI tools (ChatGPT, OpenAI; Claude, Anthropic) to assist with drafting and language editing of the text in Sections I–IX and with brainstorming figure layouts. All figures were created by the authors from data reported in the cited publications.